\documentclass[preprint,12pt,a4paper]{elsarticle}

\usepackage{amsmath,amssymb}
\usepackage{graphicx}
\usepackage{booktabs}
\usepackage{listings}
\usepackage{xcolor}
\usepackage{siunitx}
\usepackage[hidelinks]{hyperref}
\usepackage{microtype}
\usepackage{float}

\journal{SoftwareX}

\renewcommand{\Theta}{\varTheta}

\newcommand{\bk}{\mathbf{k}}
\newcommand{\bG}{\mathbf{G}}

\newcommand{\code}[1]{{\def\_{\textunderscore\allowbreak}\texttt{#1}}}
\newcommand{\pkg}{\texttt{bands\_solver\_gpu}}
\newcommand{\mpb}{MPB}
\newcommand{\bsgVersion}{0.7.1}
\newcommand{\gitPackageShort}{d97f26d}
\newcommand{\jaxVersion}{0.11.2}
\newcommand{\mpbVersion}{1.12.0}
\newcommand{\accPairs}{1234}
\newcommand{\accMedian}{\num{9.0e-8}}
\newcommand{\accMax}{\num{9.3e-7}}
\newcommand{\accOwnMax}{6\%}

\newcommand{\accMpbDefaultDiamondBad}{25}
\newcommand{\accMpbDefaultDiamondAll}{176}
\newcommand{\accMpbDefaultPrimCases}{three}
\newcommand{\accMpbDefaultPrimMax}{\num{4.7e-3}}

\newcommand{\tutBigWorstRes}{\num{2.5e-3}}
\newcommand{\tutBigUnconv}{165}
\newcommand{\tutBigPairs}{256}

\newcommand{\tutSmallBsg}{\SI{1.7}{s}}
\newcommand{\tutSmallMpb}{\SI{0.31}{s}}
\newcommand{\tutSmallStart}{\SI{0.5}{s}}
\newcommand{\tutSmallSolves}{32}

\newcommand{\tutColdExtra}{1.2 to \SI{1.9}{s}}
\newcommand{\tutSqBigBsg}{\SI{36}{s}}
\newcommand{\tutSqBigMpbWs}{\SI{6.2}{min}}

\newcommand{\tutSqBigRatioWs}{10}

\newcommand{\tutDiBigBsg}{\SI{2.3}{min}}
\newcommand{\tutDiBigMpbWs}{\SI{27}{min}}

\newcommand{\tutDiBigRatioWs}{12}
\newcommand{\tutDiBigMpbCl}{\SI{10}{min}}
\newcommand{\tutDiBigMpbProcsCl}{64}

\newcommand{\tutDiBigBsgCl}{\SI{2.1}{min}}

\newcommand{\tutDiSmallBsg}{\SI{1.5}{s}}
\newcommand{\tutDiSmallMpbWs}{\SI{1.1}{s}}
\newcommand{\tutDiSmallMpbProcsWs}{8}

\newcommand{\tutDiSmallMpbSerialWs}{\SI{2.5}{s}}
\newcommand{\tutCrossTwoD}{$256^2$}
\newcommand{\tutCrossThreeD}{$32^3$}

\newcommand{\netKMpbBands}{\num{614}}

\newcommand{\netKWinTime}{\SI{36}{min}}
\newcommand{\netKCert}{197}

\newcommand{\netFourKMpbBands}{\num{2122}}
\newcommand{\netFourKMpbGB}{\num{481}}

\newcommand{\netFourKWinTime}{\SI{6.1}{h}}
\newcommand{\netFourKCert}{199}

\newcommand{\netTenKHostGB}{215}

\newcommand{\netTenKMpbBands}{\num{5132}}

\newcommand{\netTenKMpbTB}{2.76}

\newcommand{\netTenKWinTime}{\SI{21.4}{h}}
\newcommand{\netTenKCert}{191}

\newcommand{\netTenKWorstRes}{\num{3.8e-5}}

\newcommand{\netTenKInside}{7}

\newcommand{\netWinNarrow}{2.4}

\newcommand{\netKWinOneCl}{\SI{2.3}{h}}
\newcommand{\netKBuCl}{\SI{25}{min}}
\newcommand{\netKBuBands}{612}

\newcommand{\netKWinOneOld}{\SI{6.0}{h}}

\newcommand{\netFourKHostPeakGB}{99}
\newcommand{\netWinTimeGrowth}{36}

\newcommand{\netFourKBuGB}{240}

\newcommand{\netKSpeedFour}{3.8}

\newcommand{\mpbKBuTime}{\SI{8.8}{h}}

\newcommand{\mpbKBuWsTime}{\SI{7.8}{h}}

\newcommand{\mpbTenKTgText}{Its targeted solver, asked for only the 20 states nearest the centre of the window, had not converged after \SI{24}{h} on 32 cores (nor after \SI{8.3}{h} at 1000 vertices, where we stopped it).}
\newcommand{\netKBuRatioCl}{21}

\newcommand{\netKBuMedDiff}{\num{1.3e-6}}
\newcommand{\netKBuMaxDiff}{\num{4.6e-5}}

\newcommand{\netKWinBuMaxDiff}{\num{1.6e-7}}
\newcommand{\spdMpiLo}{2.2}
\newcommand{\spdMpiHi}{5.6}
\newcommand{\spdSerialLo}{9.5}
\newcommand{\spdSerialHi}{39}

\newcommand{\spdBigMpi}{17}
\newcommand{\spdBigDouble}{2.7}
\newcommand{\spdWavevectors}{17}

\begin{document}

\begin{frontmatter}

\title{\pkg: a fast GPU plane-wave Maxwell eigensolver with bottom-up and a Chebyshev frequency-window solver and MPB backwards compatible}

\author[unifr]{Francisco Hernandez Alejandre\corref{cor1}}
\ead{fhdezale93@gmail.com}
\author[unifr]{Luis S.\ Froufe-P\'erez}
\author[unifr]{Frank Scheffold}
\cortext[cor1]{Corresponding author.}
\affiliation[unifr]{organization={Department of Physics, University of Fribourg},
  addressline={Chemin du Mus\'ee 3}, city={Fribourg}, postcode={1700}, country={Switzerland}}

\begin{abstract}
We developed a Python package that computes photonic band structures and electromagnetic modes of periodic dielectric structures on NVIDIA GPUs. It solves the same transverse plane-wave Maxwell eigenproblem as MPB (MIT Photonic Bands) for which we offer compatibility for native MPB input files in the Scheme language (ctl files) and full compatibility with the modern Python interface. We introduce two different solver modes: a deflated block LOBPCG (locally optimal block preconditioned conjugate gradient) for classical bottom-up band structure calculations and a window frequency solver which uses a Chebyshev filter diagonalization, a method used in electronic-structure calculations that, to our knowledge, had not been applied to photonic bands. When the solver's vectors do not fit in the GPU, they are kept in host memory and sent through one or several cards. For an amorphous network of dielectric rods comprising \num{10000} vertices at a resolution of $256^3$, computing every band from the lowest, as MPB does, would require \netTenKMpbTB{}~TB of memory. The window solver requires only 215 GB and finds \netTenKCert{} states around the gap in \netTenKWinTime{} on four RTX 4090 cards.
\end{abstract}

\begin{keyword}
photonic band structure \sep disordered photonic materials \sep Maxwell eigensolver \sep GPU \sep Chebyshev filter diagonalisation \sep MPB
\end{keyword}

\end{frontmatter}

\section*{Required Metadata}
\subsection*{Current code version}

\begin{table}[H]
\begin{tabular}{|l|p{6.0cm}|p{6.6cm}|}
\hline
\textbf{Nr.} & \textbf{Code metadata description} & \textbf{Please fill in this column} \\
\hline
C1 & Current code version & v0.7.1 (git tag \code{v0.7.1}; the benchmarks of this paper were run at commit \code{\gitPackageShort}) \\
\hline
C2 & Permanent GitHub link to code/repository used for this code version & \url{https://github.com/fhernandez93/bands_solver_gpu} \\
\hline
C3 & Legal Code License & MIT License \\
\hline
C4 & Code versioning system used & git \\
\hline
C5 & Software code languages, tools, and services used & Python 3.12; JAX with CUDA~12; NumPy, SciPy, h5py, Matplotlib; pytest; MkDocs for the documentation site \\
\hline
C6 & Compilation requirements, operating environments \& dependencies & Pure Python, no compilation. Linux with an NVIDIA driver supporting CUDA~12 (no system CUDA toolkit needed: \code{pip install -e ".[cuda12]"}); runs on the CPU without a GPU (\code{JAX\_PLATFORMS=cpu}). Dependencies: \code{numpy>=1.26}, \code{scipy>=1.11}, \code{h5py>=3.9}, \code{matplotlib>=3.8}, \code{jax>=0.4.30}, \code{threadpoolctl>=3.1}. \\
\hline
C7 & If available Link to developer documentation/manual & \url{https://fhernandez93.github.io/bands_solver_gpu/} \\
\hline
C8 & Support email for questions & \href{mailto:francisco.hernandezalejandre@unifr.ch}{francisco.hernandezalejandre@unifr.ch} \\
\hline
\end{tabular}
\caption{Code metadata}
\label{tab:metadata}
\end{table}

\section{Motivation and significance}
\label{sec:motivation}

The standard tool for photonic band structure calculation is \mpb{} (MIT Photonic Bands)~\cite{johnson2001,vynck2023}, which expands the magnetic field in transverse plane waves and finds the lowest eigenfrequencies of the Maxwell operator by preconditioned block minimisation. For a lattice with a simple basis, typical computations often do not exceed a few tens of bands along high-symmetry paths in the reciprocal space. However, more recently the supercell method is frequently employed in the study of the photonic properties of amorphous materials or crystals with defects. Since there is no inherent translation symmetry, it is considered that better approximations to the bulk properties of the structure are achieved for supercells as large as possible. To better predict bulk properties, even a scaling analysis for increasing supercell sizes can be required. As a consequence, three dimensional amorphous structures commonly require the computation of thousands of bands in cubic lattices with exceedingly complex basis requiring highly accurate digital representations. 

A typical case is an amorphous dielectric network: rods of a high-index material that join randomly placed vertices, similar to the bonds of amorphous silicon binding its atoms. Such a network is modelled by one large periodic cubic cell, a supercell, of $N$ vertices~\cite{florescu2009,froufe2016prl,sellers2017}, if there is a bandgap, it lies above a number of bands proportional to $N$~\cite{haberko2020}. A bottom-up solver, which starts from the lowest band, has to compute and store all of them. Each band vector grows with $N$, so the memory grows as $N^2$ and the orthogonalisation work as $N^3$. Haberko et al.\ write that a calculation with high resolution and large supercells is ``prohibitively expensive both in terms of memory and computer time''; their full network exceeded the memory available, and they computed the first thousand bands of a smaller cell on $128^3$ grid points instead~\cite[Supplementary Methods]{haberko2020}. Klatt et al.\ report about 70 CPU-years for a study of networks of up to 1000 vertices~\cite{klatt2021}. However, the open questions concerning these materials, such as whether the gap exists in large samples and how states at its edges are localised~\cite{klatt2022,vynck2023}, concern only few hundred states around the gap (at one wavevector, one state per band) in systems larger than these; the thousands of bands below them are not needed.

In the common implementations, two characteristics of highly efficient band solvers are missing. The first is a plane-wave solver that uses accelerators, such as graphic processing units, to offload part of the computational burden. The operator is applied with fast Fourier transforms, which run efficiently on graphics cards, but \mpb{} runs on CPUs. The GPUs eigensolvers published so far for photonic crystals use finite-difference grids and compute only the few lowest bands of a primitive cell~\cite{huang2019gpu,lyu2021fame,jin2026kernel}; we are aware of only one report of a 2D plane-wave solver that can run on GPUs~\cite{palmer2020peacock}.

The second characteristic needed is to rely on algorithms that compute the states in a frequency interval of interest without including the ones below it, as already noted in 2008~\cite{rodriguez2008}. Indeed, \mpb{} has a targeted solver~\cite{wang1994,johnson2001}, but the \mpb{} documentation describes its convergence as poor, and it returns the few states nearest to the target rather than every state in a predefined frequency interval~\cite{mpbintro}. Other routes to compute states inside the spectrum of photonic bands are Jacobi--Davidson iterations~\cite{kamalakis2018}, contour integrals for dispersive metallic crystals~\cite{huang2021contour} and time-domain simulations~\cite{chan1995}.

In electronic-structure calculations the same difficulty is handled with polynomial filters. Chebyshev-filtered subspace iteration~\cite{zhou2006,zhou2006pre,zhou2014} replaced the diagonalisation of the lowest (occupied) states in density-functional codes~\cite{levitt2015,winkelmann2019chase}. For states in the interior of the spectrum one uses a polynomial of the Hamiltonian that is close to one inside the wanted interval and close to zero outside it. Spectrum slicing runs a Lanczos recurrence with this polynomial~\cite{schofield2012,fang2012,li2016trlan,li2019evsl}; Chebyshev filter diagonalisation applies it to a block of vectors and diagonalises the Hamiltonian in the filtered block~\cite{pieper2016,kreutzer2018}. Unlike rational filters~\cite{polizzi2009} and shift-and-invert~\cite{grimes1994}, a polynomial filter needs only products with the operator, not linear solvers. Such filters have also been used for planetary normal modes~\cite{shi2018}, many-body spectra~\cite{sierant2020} and microwave cavities~\cite{li2019evsl}, one of which encloses a finite photonic crystal~\cite{banova2014thesis}. To our knowledge polynomial filters have not been applied to the Bloch eigenproblem of a periodic dielectric structure.

\pkg{}, written in Python on JAX~\cite{jax2018}, supplies both: a plane-wave solver for NVIDIA graphics cards that reads \mpb{}'s input files (control files written in Scheme, typically with extension .ctl), and in it a frequency-window solver based on Chebyshev filter diagonalisation.  

The design and the choice of methods (the transverse-basis operator, JAX as the GPU layer, Chebyshev filtering and DOS counting estimator using a kernel polynomial method (KPM)) are the authors responsibility. The implementation was produced with substantial assistance from an AI coding agent (Opus 5.5, Fable 5.1 and 5.2, Anthropic), as the repository's build logs document.

\section{Software description}
\label{sec:software}

\subsection{Problem, interfaces and architecture}
\label{sec:architecture}

The package solves \mpb{}'s discrete problem~\cite{johnson2001}: given the same permittivity grid, the two codes apply the same operator. At a Bloch wavevector $\bk$ the magnetic field is expanded in plane waves $\bk+\bG$ on a regular grid, with two transverse amplitudes per plane wave, and the eigenproblem is
\begin{equation}
  \Theta_{\bk}\,h = \Big(\frac{\omega}{c}\Big)^{2} h, \qquad
  \Theta_{\bk} = -(\bk+\bG)\times\,\mathcal{F}\,\varepsilon^{-1}\,\mathcal{F}^{-1}\,(\bk+\bG)\times ,
  \label{eq:theta}
\end{equation}
where the discrete Fourier transform $\mathcal{F}$ acts on the field, not on the permittivity: $\mathcal{F}^{-1}$ takes the plane-wave amplitudes to values at the grid points $\mathbf{r}$, where they are multiplied by $\varepsilon^{-1}(\mathbf{r})$, and $\mathcal{F}$ takes the product back. The operator is applied matrix-free: one application of $\Theta_{\bk}$ (written $\Theta$ below) to a vector costs three inverse and three forward FFTs. In two dimensions the two polarisations, TE and TM, are scalar problems with four and two FFTs. Frequencies are reported as $\nu=\omega a/2\pi c$, where $a$ is the unit of length of the control file.

\begin{figure}[t]
  \centering
  \includegraphics[width=\linewidth]{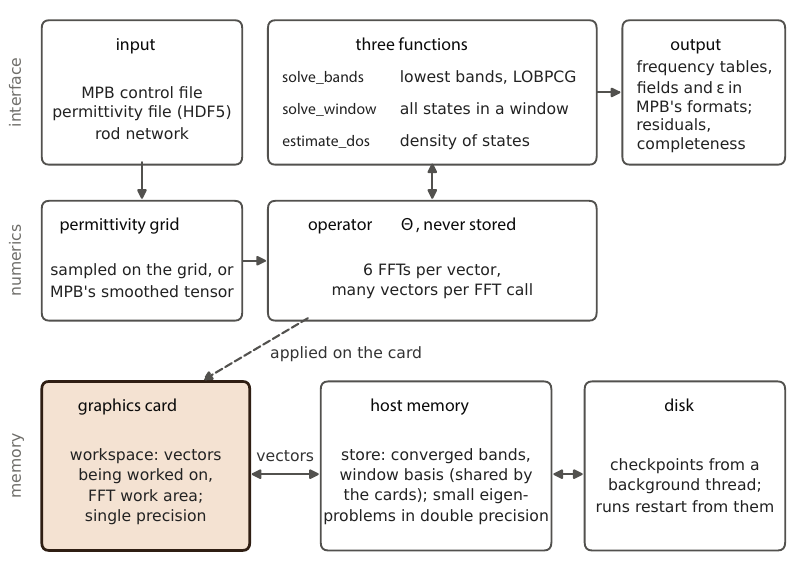}
  \caption{Layout of \pkg{}. The two solvers and the density-of-states estimate share one matrix-free operator; the card holds the vectors being worked on, the host those that do not fit on it.}
  \label{fig:architecture}
\end{figure}

A structure is given as the geometric objects of an \mpb{} ctl file (spheres, cylinders and blocks of isotropic dielectric), as a permittivity array in \mpb{}'s HDF5 layout, or as a list of rod end points for networks. The package has three main functions (Fig.~\ref{fig:architecture}): \code{solve\_bands} computes the lowest bands along a path of wavevectors, \code{solve\_window} all states in a frequency interval (the window), and \code{estimate\_dos}  the approximated density of states at one wavevector: the number of states per unit frequency, $\sum_n\delta(\nu-\nu_n(\mathbf{k}))$, at that $\mathbf{k}$, without the integral over the Brillouin zone. The command \code{bsg-ctl} runs an \mpb{} ctl file and writes \mpb{}'s frequency table in csv format and the fields as HDF5 files (Listing~\ref{lst:use}); its reader covers the constructs of \mpb{}'s tutorial files and stops with an error at what it cannot resolve, mostly non-cubic supercell examples. By default the package samples the permittivity at the grid points, without smoothing the interfaces; with \code{-{}-eps-from-mpb} it lets \mpb{} build its smoothed permittivity tensor~\cite{kottke2008} and solves on exactly that grid, which is how the frequency comparisons below were made. Cells must be orthogonal in three dimensions; in two dimensions any lattice is accepted.

\begin{lstlisting}[float=tbp, caption={Installation and typical calls: two of \mpb{}'s tutorial control files from the shell, and a periodic (gyroid) network of rods from Python.}, label={lst:use}]
# shell, in a clone of the repository
pip install -e ".[cuda12]"
# an MPB control file; then one solved on the permittivity grid that MPB builds
bsg-ctl examples/mpb_tutorial/sq_rods.ctl
bsg-ctl examples/mpb_tutorial/diamond.ctl --eps-from-mpb

# Python
import bands_solver_gpu as bsg
# rods given by their end points, sampled on a 32^3 grid in a box of side 2.288
eps = bsg.load_structure("examples/srs_crystal/srs_cell_N8_ends.txt",
                         resolution=32, box_size=2.288)
# wavevector path Gamma-X-M-R-Gamma (Gamma is k = 0), 3 points between corners
kp = bsg.kpath("GXMRG", n_interp=3)
# the 12 lowest bands at every wavevector of the path
bands = bsg.solve_bands(eps, kp, num_bands=12)
# density of states at k = 0 from a polynomial of degree 3000, and the
# estimated number of states between nu = 0.60 and 0.72
dos = bsg.estimate_dos(eps, degree=3000)
print(dos.count(0.60, 0.72))
# every state in that window, at each wavevector of the path
window = bsg.solve_window(eps, kp, freq_range=(0.60, 0.72))
# estimated number of missed states at the first wavevector
print(window.audit[0]["missed_estimate"])
\end{lstlisting}

The arithmetic is split between the graphics card (denoted simply 'the card', below) and the host computer (the host). FFTs, products with $\varepsilon^{-1}$, inner products and the linear combinations of vectors run on the card in single precision (double precision is an option, 5 to 19 times slower for a bottom-up solve on consumer cards). The small dense eigenproblems that both solvers produce are solved on the host in double precision, which makes this a mixed-precision scheme~\cite{higham2022}.

\subsection{Bottom-up solver}
\label{sec:bottomup}

\code{solve\_bands} is a locally optimal block preconditioned conjugate gradient (LOBPCG) iteration~\cite{knyazev2001} with \mpb{}'s preconditioner~\cite{johnson2001}. Bands are computed in blocks sized to the card. Each block is iterated until the relative residual $\lVert\Theta x-\lambda x\rVert/\lVert\Theta x\rVert$ of its lowest members is below the tolerance ($10^{-4}$ in single precision); these are then \emph{locked}, that is, removed from the iteration and kept fixed, and later blocks are kept orthogonal to them~\cite{knyazev2007blopex}. A block whose residuals stall above the tolerance, as happens in single precision on grids that are fine compared with the wavelength, is locked as it is and its bands are reported as unconverged. Blocks are orthonormalized by the SVQB method~\cite{stathopoulos2002}. The eigenvalue error is second order in the residual~\cite{saad2011}, so this tolerance does not limit the frequencies: on the tutorial problems they agree with \mpb{}'s up to $10^{-6}$ residuals, a level set by single-precision rounding (Section~\ref{sec:tutorial}). Eigenvectors are less accurate: their error is of the order of the residual divided by the relative distance to the nearest eigenvalue.

\subsection{Frequency-window solver}
\label{sec:window}

\begin{figure}[t]
  \centering
  \includegraphics[width=\linewidth]{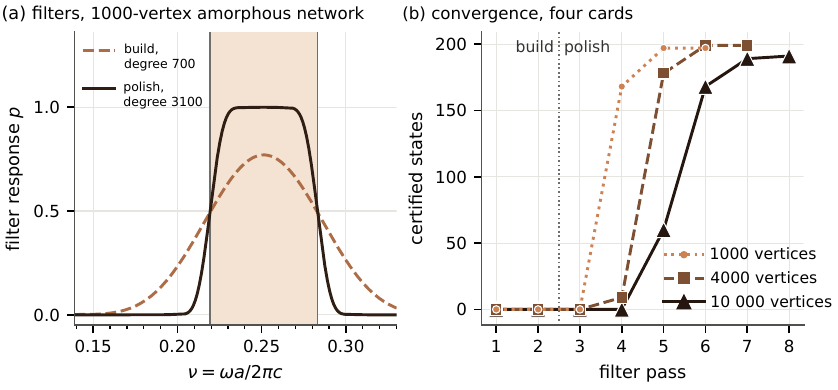}
  \caption{The window solver. (a) Factor $p$ by which the build and polish filters multiply an eigenvector of frequency $\nu$, for the window (shaded) of the amorphous network of 1000 vertices of Section~\ref{sec:networks}. (b) Certified states after each filter pass for the three networks of that section, on four cards.}
  \label{fig:method}
\end{figure}

\code{solve\_window} filters a set of random vectors with a polynomial $p$ of $\Theta$ that is close to one inside the window and close to zero outside, and then diagonalises $\Theta$ in the filtered set (Chebyshev filter diagonalisation~\cite{pieper2016}), in four steps.
\begin{enumerate}
  \item \emph{Count.} The number of states in the window $[\nu_1,\nu_2]$ is the trace of the window's indicator function of $\Theta$. It is estimated from a polynomial expansion of that function applied to a few random probe vectors (the kernel polynomial method~\cite{weisse2006,lin2016,hutchinson1990,dinapoli2016}). The solver starts from $m$ random vectors, its basis, by default 1.5 times the estimated count.
  \item \emph{Filter.} Every basis vector $x$ is replaced by $p(\Theta)x$, where $p$ is the Chebyshev expansion of the indicator function of the window, damped with the Jackson kernel~\cite{jackson1912,weisse2006} (Fig.~\ref{fig:method}a). We prefer this kernel to the sharper Lanczos kernel of Pieper et al.\ because the filter is non-negative and its transition width, the range over which it falls from one to zero, is known in closed form and sets the polynomial degree. The three-term recurrence costs one application of $\Theta$ per degree and per vector.
  \item \emph{Rayleigh--Ritz.} The basis is orthonormalized and the unfiltered $\Theta$ is diagonalised in it. We call an approximate eigenpair of this step (a Ritz pair) \emph{converged} when its residual is below the tolerance of Section~\ref{sec:bottomup}, and \emph{certified} (converged) when its Ritz value also lies inside the window.
  \item \emph{Repeat.} Steps 2 and 3 are repeated; each repetition is a pass. The first two passes use a filter whose transition width is half the width of the window (the \emph{build} filter); up to six further passes use one whose transition width is a tenth of the window (the \emph{polish} filter). The iteration ends when every Ritz value in the window is certified, when the remaining ones are classed as spurious, that is, as products of the projection that are not eigenvalues of $\Theta$ (the filter shrinks such a Ritz vector to less than $p(\lambda)/10$, and the certified set no longer changes), or after the last pass.
\end{enumerate}
The polynomial degree is proportional to $\nu_{\max}/(\nu_2-\nu_1)$, where $\nu_{\max}$ is the highest frequency the grid supports, so narrow windows on fine grids are expensive (Table~\ref{tab:networks}). Almost all the cost lies in the filter's applications of $\Theta$; each vector is filtered on its own, so the work divides among cards.

Filter methods give no guarantee that all states of the window were found; existing codes rely on an oversized basis~\cite{pieper2016} or extra restarts~\cite{li2019evsl}, and the lack of a completeness test has been noted for the contour-integral solver FEAST~\cite{kramer2013}. \code{solve\_window} therefore ends with such a test, which we call the audit. The count of step~1 is repeated at twice the degree of the polish filter, with probe vectors from which the converged eigenvectors have been projected out, so that only states not yet found are counted (a deflation known from trace estimation~\cite{gambhir2017,meyer2021}). The filter's response to the converged states just outside the window is subtracted; what is left estimates the number of missed states, and the audit succeeds when it is below one half. This is an estimate, not a proof: its standard error is about one half, so a single missed state can escape it. The finite degree also broadens the estimate at the window edges, so the audit can fail when the density of states is high there (Section~\ref{sec:networks}).

\subsection{Memory}
\label{sec:memory}

The vectors of a large problem do not fit on a graphics card. A vector holds two complex amplitudes per grid point, which in single precision is $16\,N_xN_yN_z$ ($32\,N_xN_yN_z$ in double precision) bytes on a grid of $N_x\times N_y\times N_z$ points: \SI{34}{MB} at $128^3$ and \SI{268}{MB} at $256^3$, so a card with \SI{24}{GB} holds fewer than a hundred vectors at $256^3$. The package keeps the vectors in host memory and uses the card as a workspace, so that the host memory, not the card, limits the size of the problem. Vectors go through the card in \emph{chunks}, groups that share one FFT call.

\emph{Locked bands.} In the bottom-up solver the converged bands are kept on the card if the whole set will be smaller than \SI{4}{GB}. Otherwise they are kept in pinned (page-locked) host memory, and each orthogonalization against them sends them through the card in chunks of \SI{0.75}{GB}. The next chunk is uploaded while the current one is being projected out.

\emph{Window bases.} When the basis and its working copies do not fit on the card, the basis is kept in host memory and sent through the card in chunks of up to eight vectors (one at $256^3$). Kreutzer et al.~\cite{kreutzer2018} did this for the filter with CUDA unified memory; here the transfers are explicit and cover the Rayleigh--Ritz step and the audit as well. A Rayleigh--Ritz step sends the whole basis through the card several times and needs a second host copy for the rotated vectors, so a solve needs two copies of the basis in host memory and a few GB more. The package refuses to start a solve if two copies exceed the memory available to the process.

\emph{Several cards.} A basis kept in host memory is not tied to one card: its chunks are distributed over the cards of a node, each with its own copy of the operator. For the amorphous network of 1000 vertices (Section~\ref{sec:networks}), four RTX~4090 cards are \netKSpeedFour{} times as fast as one.

\emph{Checkpoints.} Long runs write checkpoints and can resume from them; a basis kept in host memory is written by a background thread while the filter continues. Under Slurm a run stops before its time limit and asks to be requeued.

\subsection{What sets the speed}
\label{sec:fast}

Most of the time goes into FFTs, and the package gives them to cuFFT in batches, a whole chunk of vectors per call. Single precision halves the memory traffic. JAX compiles the numerical routines when they are first called and caches them on disk, so only the first run for a given grid and block size pays for it. Small problems are limited by the round trips between Python and the card, not by arithmetic; for them a LOBPCG iteration is four compiled calls. A bottom-up solve of many bands is limited by the transfer of locked bands from host to card (Section~\ref{sec:memory}); for this reason only the preconditioned residuals, which are computed fresh each time, are orthogonalized against the locked bands in every iteration. The block's approximate eigenvectors are combinations of vectors already orthogonal to the locked bands and drift only by rounding, so they are orthogonalized every tenth iteration.

\section{Illustrative examples}
\label{sec:examples}

All runs use package version~\bsgVersion{} with JAX~\jaxVersion{} and \mpb{}~\mpbVersion{} on the machines of Table~\ref{tab:hosts}. The package runs in single precision, although double precision is supported. \mpb{} was built from source with FFTW, OpenBLAS and MPICH and runs in double precision (its default), at its predetermined block size and tolerance. On each machine \mpb{} was run serially and with 4 to 64 MPI processes, one per core, and the fastest of these is quoted. Times are wall-clock times of the whole command, the fastest of three runs (a single run above two minutes); for our package the compiled code was already cached on disk, that is with a \emph{warm} kernel.

\begin{table}[t]
  \centering\small
  \resizebox{\linewidth}{!}{\begin{tabular}{llll}
\toprule
Machine & Graphics card & CPU & RAM (GB) \\
\midrule
workstation & RTX 4090, \SI{24}{GB} & i9-14900K, 24 cores & 128 \\
cluster node & 8 $\times$ RTX 4090, \SI{24}{GB} & 2 $\times$ EPYC 9554, 128 cores & 512 \\
older desktop & RTX 3090, \SI{24}{GB} & i9-11900K, 8 cores & 64 \\
laptop & RTX 4080 (laptop), \SI{12}{GB} & i9-14900HX, 24 cores & 64 \\
\bottomrule
\end{tabular}
}
  \caption{Machines. \mpb{} ran on the CPUs of the workstation and of one cluster node.}
  \label{tab:hosts}
\end{table}

\subsection{\mpb{}'s tutorial problems}
\label{sec:tutorial}

The first test asks whether the package reproduces \mpb{}, and at what cost, on the small crystals of \mpb{}'s tutorial. We ran four of the tutorial's control files, unchanged, through \code{bsg-ctl}, and two that we wrote (Table~\ref{tab:tutorial}): the tutorial's point defect in a $5\times5$ supercell, and \mpb{}'s diamond lattice of spheres in its cubic cell of eight spheres.

\begin{table}[t]
  \centering
  \resizebox{\linewidth}{!}{\begin{tabular}{llllll}
\toprule
 & & & & \multicolumn{2}{l}{time (s)} \\
Problem & grid & bands & wavevectors & package & \mpb{} \\
\midrule
square lattice of rods & $32\times32$ & 8 TE + 8 TM & 16 & 1.68 & 0.31 \\
triangular lattice of rods & $32\times32$ & 8 TE + 8 TM & 16 & 1.73 & 0.26 \\
triangular lattice of holes & $32\times32$ & 8 TE + 8 TM & 16 & 1.73 & 0.31 \\
honeycomb lattice of rods & $32\times32$ & 8 TE + 8 TM & 16 & 1.73 & 0.36 \\
point defect in a $5\times5$ supercell & $80\times80$ & 50 TM & 1 & 0.89 & 0.92 \\
diamond lattice of spheres, cubic cell & $16\times16\times16$ & 20 & 9 & 1.48 & 1.12 \\
\bottomrule
\end{tabular}
}
  \caption{\mpb{}'s tutorial problems on the tutorial's grids, on the workstation; the last two rows are our variants.}
  \label{tab:tutorial}
\end{table}

\begin{figure}[tbp]
  \centering
  \includegraphics[width=\linewidth]{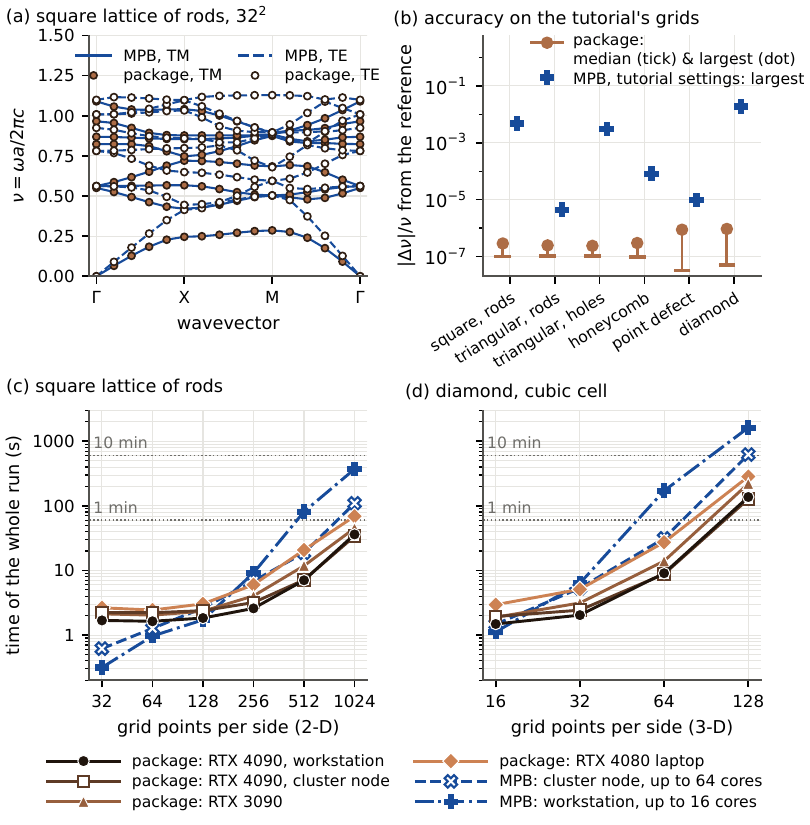}
  \caption{\mpb{}'s tutorial problems. (a) Bands of the square lattice of rods: the package's points lie on \mpb{}'s lines. (b) Relative frequency difference from the reference (\mpb{} at tolerance $10^{-10}$), on the grids of Table~\ref{tab:tutorial}. (c, d) Time of the whole run against the grid; the package is faster from \tutCrossTwoD{} and \tutCrossThreeD{} upwards.}
  \label{fig:tutorial}
\end{figure}

\emph{Accuracy.} On the permittivity grid built by \mpb{}, the \accPairs{} non-zero frequencies of Table~\ref{tab:tutorial} differ from a reference by \accMedian{} in the median and \accMax{} at most (Fig.~\ref{fig:tutorial}b). The reference is \mpb{} with tolerance $10^{-10}$ and twice the bands. With the tutorial's settings \mpb{} itself is less accurate: its highest band is off by up to \accMpbDefaultPrimMax{} in \accMpbDefaultPrimCases{} of the four primitive cells, and \accMpbDefaultDiamondBad{} of the \accMpbDefaultDiamondAll{} frequencies of the diamond cell deviate by more than $10^{-5}$. On the largest grids compared, $1024^2$ and $64^3$, the package's frequencies agree with the six digits that \mpb{} prints to one unit of the last. On its own permittivity grid, which has no interface smoothing, the package differs from \mpb{} by up to \accOwnMax{} on the tutorial's grids; this is a difference between two discretisations, not between the solvers.

\emph{Time.} On the tutorial's grids for small 2D problems \mpb{} is the faster code on the primitive cells and about level with the package on the two larger cells (Table~\ref{tab:tutorial}). The square lattice at $32^2$ takes \mpb{} \tutSmallMpb{} and the package \tutSmallBsg{}, of which \tutSmallStart{} is the start-up of Python and JAX and the rest the \tutSmallSolves{} small solves; a first run, which compiles the code, takes \tutColdExtra{} longer. The package overtakes \mpb{} on the same workstation at \tutCrossTwoD{} and at \tutCrossThreeD{} (Fig.~\ref{fig:tutorial}c,~d). At $1024^2$ the package needs \tutSqBigBsg{} and \mpb{} \tutSqBigMpbWs{} on the workstation, a factor of \tutSqBigRatioWs{}. On this grid the residuals of \tutBigUnconv{} of the \tutBigPairs{} pairs of band and wavevector stall above the tolerance, at up to \tutBigWorstRes{}, while the frequencies agree with \mpb{}'s to its sixth digit. For the diamond cell at $128^3$, where no band stalls, the package needs \tutDiBigBsg{} and \mpb{} \tutDiBigMpbWs{} on the workstation, a factor of \tutDiBigRatioWs{}; on the cluster node \mpb{} needs \tutDiBigMpbCl{} on \tutDiBigMpbProcsCl{} cores and the package \tutDiBigBsgCl{} on one card.

\subsection{Large amorphous networks}
\label{sec:networks}

\begin{figure}[tbp]
  \centering
  \includegraphics[width=\linewidth]{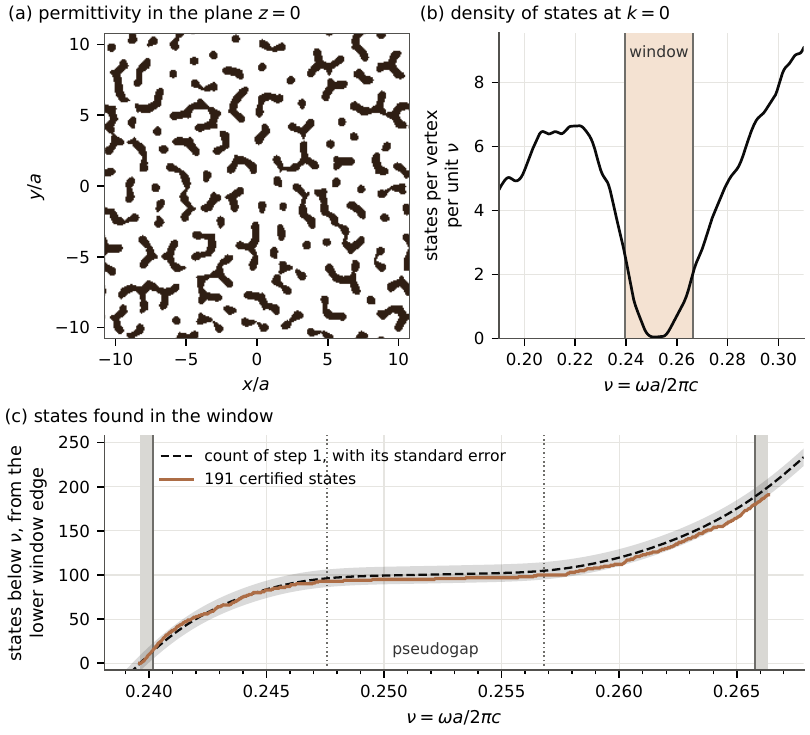}
  \caption{The amorphous network of \num{10000} vertices on a $256^3$ grid. (a) Permittivity on the grid in the plane $z=0$, through the middle of the box: rods dark, air white. (b) Density of states at $k=0$, with the window (shaded). (c) Cumulative number of certified states (line) against the count of step~1 that placed the window (dashed). Grey strips at the edges: completeness not established; dotted lines: the pseudogap.}
  \label{fig:network}
\end{figure}

The second test asks whether the states around the gap can be computed where the bottom-up approach runs out of memory. It uses the amorphous networks of rods of Section~\ref{sec:motivation}, in which every vertex has three neighbours~\cite{sellers2017,aguilar2026agn}, with $N=1000$, 4000 and \num{10000} vertices in periodic cubic boxes of side $N^{1/3}a$, so that $a^3$ is the volume per vertex (Fig.~\ref{fig:network}a). The rods have radius $0.29\,a$ and refractive index of 2.9 (filling fraction 22\%), and the grids have $128^3$, $192^3$ and $256^3$ points; both codes read the same permittivity file. All results are for the wavevector $k=0$ (the point $\Gamma$). There the gap is a pseudogap, a range with very few states, near $\nu=0.25$ (Fig.~\ref{fig:network}b), above band $N/2$.  

For each network the window was chosen from the estimated KPM (Kernel Polynomial Method) density of states to hold about 200 states, 100 on either side of the centre of the pseudogap. The window solver's basis, the set of $m$ random vectors it starts from (Section~\ref{sec:window}), had $m=400$ vectors, twice the number of states in the window (Table~\ref{tab:networks}). \mpb{}, which computes bands from the lowest upwards, was asked for every band up to the top of the window, plus a few spare bands above it.

\begin{table}[t]
  \centering
  \resizebox{\linewidth}{!}{\begin{tabular}{lccc}
\toprule
vertices, $N$ & 1000 & 4000 & \num{10000} \\
\midrule
grid & $128^3$ & $192^3$ & $256^3$ \\
window, $\nu$ & 0.2194--0.2831 & 0.2332--0.2662 & 0.2396--0.2664 \\
\mpb{}: bands requested & \num{614} & \num{2122} & \num{5132} \\
\mpb{}: memory for these bands (GB) & \num{41} & \num{481} & \num{2755} \\
\mpb{}: time, 64 cores & \SI{8.8}{h} & $\approx$\SI{10}{d} (estimate) & out of memory \\
package bottom-up: time, one card & \SI{25}{min} & $\approx$\SI{5}{d} (estimate) & not run \\
window solver: filter degrees (build, polish) & \num{700}, \num{3100} & \num{1200}, \num{5600} & \num{1400}, \num{6800} \\
window solver: host memory, two copies of the basis (GB) & 27 & 91 & 215 \\
window solver: time, four cards & \SI{36}{min} & \SI{6.1}{h} & \SI{21.4}{h} \\
states found (certified) & 197 & 199 & 191 \\
audit: missed states, estimate $\pm$ standard error & $-0.3\pm0.5$ & $-0.2\pm0.6$ & $4.8\pm0.7$ \\
\bottomrule
\end{tabular}
}
  \caption{Characteristics of the analysis of three realizations with $N$ vertices of the same type of amorphous rod network at wavevector $k=0$: \mpb{} was run on 64 of the 128 CPU cores of a cluster node, while the package was run on one or four of its eight GPU cards. The window solver employed a basis of 400 vectors.}
  \label{tab:networks}
\end{table}

\begin{figure}[tbp]
  \centering
  \includegraphics[width=\linewidth]{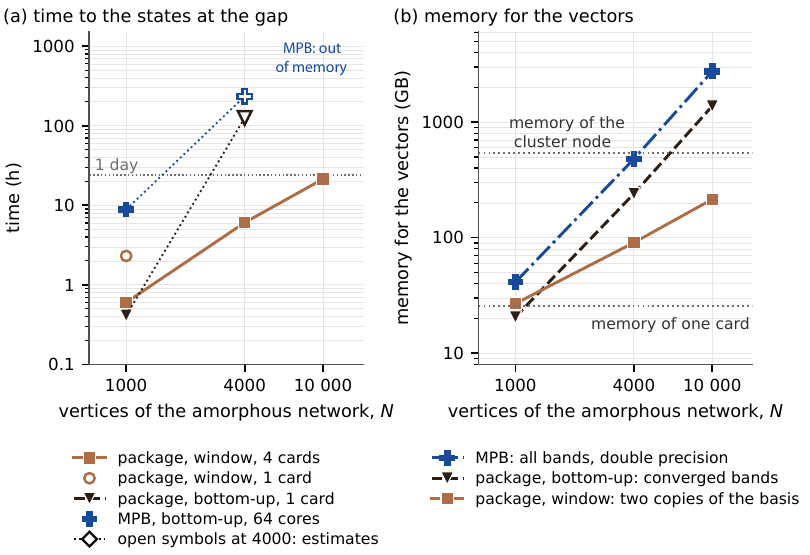}
  \caption{Cost of computing the states around the gap of  the amorphous networks reported in Table~\ref{tab:networks} with nodes $N=1000,4000,10000$. (a) Time; open symbols are estimates. (b) Memory for the vectors, computed from the band counts.}
  \label{fig:scaling}
\end{figure}

\emph{1000 vertices.} At this size bottom-up is the faster route, because a third of all bands up to the top of the window lie inside it. On 64 cores \mpb{} computes its \netKMpbBands{} bands in \mpbKBuTime{} (Fig.~\ref{fig:scaling}a; \mpbKBuWsTime{} on the 16 cores of the workstation). On one RTX~4090 of the same node the package's bottom-up solver computes \netKBuBands{} of them in \netKBuCl{}, \netKBuRatioCl{} times faster. The two sets of frequencies differ by \netKBuMedDiff{} in the median, the rounding of \mpb{}'s six printed digits, and by up to \netKBuMaxDiff{} in a few pairs of close frequencies. The window solver converges \netKCert{} states in \netKWinOneCl{} on one card and \netKWinTime{} on four (\netKWinOneOld{} on the older desktop's RTX~3090). They agree with the bottom-up frequencies to \netKWinBuMaxDiff{}, and the audit succeeds.

\emph{4000 vertices.} \mpb{}'s \netFourKMpbBands{} bands would take \netFourKMpbGB{}~GB, nearly all the memory of the node, and it would take about 10 days on 64 cores. The package's bottom-up solver, which keeps \netFourKBuGB{}~GB of locked bands in host memory, takes 5 days in one RTX 4090 card. The window solver certifies \netFourKCert{} states in \netFourKWinTime{} on four cards with a peak of \netFourKHostPeakGB{}~GB of host memory, and its audit succeeds.

\emph{\num{10000} vertices.} \mpb{} needs \netTenKMpbBands{} bands, \netTenKMpbTB{}~TB in all and five times the memory of the node; the run fails at allocation. \mpbTenKTgText{}

The window solver (Fig.~\ref{fig:network}) keeps two copies of its 400 vectors, \netTenKHostGB{}~GB, in host memory. In \netTenKWinTime{} on four cards it certifies \netTenKCert{} states with residuals below \netTenKWorstRes{}, \netTenKInside{} of them inside the pseudogap.

Fig.~\ref{fig:scaling}b shows the memory of the bottom-up approach, which grows nearly as $N^2$ and outgrows the node. The window solver keeps a basis whose size is set by the number of states wanted, so its memory grows only with the grid, as $N$. Its time grows faster, by a factor of \netWinTimeGrowth{} for ten times the vertices: a window that holds a fixed number of states narrows as $N$ grows (here by a factor of \netWinNarrow{}), the filter degree rises in proportion, and each application of $\Theta$ acts on a larger grid.

\section{Impact}
\label{sec:impact}

With the package, the states near the gap can be computed with plane waves for larger disordered structures. Until now the size of a three-dimensional supercell was limited by the memory needed for every band below the gap; published work stops at about a thousand vertices~\cite{klatt2021,siedentop2024} or a thousand bands~\cite{haberko2020}. The window solver reached the bandgap region in an amorphous network of \num{10000} vertices in a day on four consumer cards and \netTenKHostGB{}~GB of host memory. Questions that depend on sample size, such as how the density of states in a pseudogap scales with volume and over what length the band-edge states are localized~\cite{vynck2023}, can therefore be studied.

Because the package reads \mpb{}'s control files and writes \mpb{}'s tables, existing input files and post-processing can be kept, and from \tutCrossTwoD{} and \tutCrossThreeD{} grid points upwards one card is faster than \mpb{} on a cluster-grade processor. A laptop's card is enough for this (Table~\ref{tab:speed}). At $32^3$ in single precision the package is \spdMpiLo{} to \spdMpiHi{} times faster than \mpb{} with MPI on the processor of the same machine, and \spdSerialLo{} to \spdSerialHi{} times faster than \mpb{} on one core; at $64^3$ it is \spdBigMpi{} times faster than \mpb{} with MPI. In double precision it is about level with \mpb{} at $32^3$ and \spdBigDouble{} times faster at $64^3$. On smaller three-dimensional grids only \mpb{} in its best configuration is faster than the package: for the diamond cell at $16^3$ \mpb{} needs \tutDiSmallMpbWs{} on \tutDiSmallMpbProcsWs{} MPI processes and \tutDiSmallMpbSerialWs{} on one core, the package \tutDiSmallBsg{} (Table~\ref{tab:tutorial}). On the two-dimensional primitive cells at $32^2$ \mpb{} is ahead in every configuration, by about a second.

\begin{table}[t]
  \centering
  \resizebox{\linewidth}{!}{\begin{tabular}{llllllll}
\toprule
 & & & & \multicolumn{2}{l}{\mpb{}, time (s)} & \multicolumn{2}{l}{package, time (s)} \\
Machine & problem & grid & bands & one core & MPI & single & double \\
\midrule
laptop & gyroid crystal of rods & $32^3$ & 12 & 47 & 8.8 & 3.3 & 12.5 \\
laptop & amorphous network, 1000 vertices & $32^3$ & 40 & 287 & 41 & 7.4 & 37.9 \\
\addlinespace
workstation & gyroid crystal of rods & $32^3$ & 12 & 21 & 4.8 & 2.2 & 6.6 \\
workstation & amorphous network, 1000 vertices & $32^3$ & 40 & 115 & 25 & 4.5 & 17.6 \\
workstation & gyroid crystal of rods & $64^3$ & 50 & -- & 805 & 47 & 300 \\
\bottomrule
\end{tabular}
}
  \caption{Band structures along \spdWavevectors{} wavevectors on small three-dimensional grids: time of the whole command, \mpb{} on the processor and the package on the card of the same machine (laptop and workstation of Table~\ref{tab:hosts}). Measured on 30 November 2026 for the package's documentation, with the same package version and a warm kernel; \mpb{} is the Ubuntu package (1.11.1) on the laptop and a conda-forge build (1.12.0) on the workstation. MPI: the fastest of 8, 16 and 24 processes. At $32^3$ both codes read the same permittivity file; at $64^3$ the rods are geometry objects, which \mpb{} smooths and the package does not.}
  \label{tab:speed}
\end{table}

Neither the filter, the audit nor the division of memory between card and host is specific to plane waves; they need only products with the operator.

The package is new and has no users outside our group yet; it is released with a test suite, documentation and a worked example of the 1000-vertex network.

\section{Conclusions}
\label{sec:conclusions}

\pkg{} solves \mpb{}'s plane-wave eigenproblem on graphics cards. On \mpb{}'s tutorial problems it agrees with \mpb{} to better than $10^{-6}$ and, in single precision, is faster from \tutCrossTwoD{} and \tutCrossThreeD{} grid points upwards with MPB at its best configuration. Its main contribution is the frequency-window solver, which brings Chebyshev filter diagonalisation from electronic-structure calculations to photonic bands; its basis is kept in host memory and shared among the cards of a node. With it we computed states around the gap of an amorphous dielectric network of \num{10000} vertices, for which \mpb{}'s bottom-up solver would need \netTenKMpbTB{}~TB of memory. In single precision the residuals reach $10^{-4}$ and stall above it on the finest two-dimensional grids; three-dimensional cells must be orthogonal; and the audit is a stochastic estimate that loses resolution at the edges of a window where the density of states is high. Benchmarks on data center grade GPUs, like the H200 which is the best option for double precision calculations, and non-orthogonal cells are the next steps.

\section*{CRediT authorship contribution statement}
\textbf{Francisco Hernandez Alejandre:} Conceptualization, Methodology, Software, Validation, Investigation, Writing -- original draft, Writing -- review \& editing. \textbf{Luis S.\ Froufe-P\'erez:} Conceptualization, Methodology, Supervision, Writing -- review \& editing. \textbf{Frank Scheffold:} Conceptualization, Supervision, Funding acquisition, Writing -- review \& editing.

\section*{Declaration of competing interest}
The authors declare that they have no known competing financial interests or personal relationships that could have appeared to influence the work reported in this paper.

\section*{Data availability}
The software is available at \url{https://github.com/fhernandez93/bands_solver_gpu} under the MIT license. The benchmark protocol, the scripts, the record of every run, and the notebook that produces the figures and numbers of this paper are in a companion repository.

\section*{Declaration of generative AI and AI-assisted technologies in the manuscript preparation process}
During the preparation of this work the authors used AI coding agents (Claude, Anthropic) to write  a substantial part of the code of the package and some of the text of this manuscript under their direction. The authors reviewed and edited the content as needed and take full responsibility for the content of the published article.

\section*{Acknowledgements}
We thank the developers of MPB, whose conventions the package adopts. 
This work was supported by the Swiss National Science Foundation(SNSF) through Sinergia Grant No.216659. F.S. acknowledges support from SNSF Grant No. 188494, and L.S.F.P.from SNSF Grant No.197146.

\bibliographystyle{elsarticle-num}
\bibliography{refs}

\end{document}